\documentclass[conference]{IEEEtran}
\IEEEoverridecommandlockouts
\usepackage{cite}
\usepackage{amsmath,amssymb,amsfonts}
\usepackage{algorithmic}
\usepackage{graphicx}
\usepackage{textcomp}
\usepackage{xcolor}
\usepackage{subcaption}
\usepackage{booktabs}
\def\BibTeX{{\rm B\kern-.05em{\sc i\kern-.025em b}\kern-.08em
    T\kern-.1667em\lower.7ex\hbox{E}\kern-.125emX}}
\begin{document}

\title{Caerus: Data-Plane Localized Failure Recovery for
LEO Satellite Traffic Engineering}

\author{
\IEEEauthorblockN{Kun Zhang\textsuperscript{*},
Jingyi Qian\textsuperscript{\dag},
Lin Shang\textsuperscript{\dag},
Jin Zhao\textsuperscript{*},
Yue Gao\textsuperscript{*},
Kun Qiu\textsuperscript{*}}
\IEEEauthorblockA{\textsuperscript{*} Fudan University, Shanghai, China (Email: zhangk25@m.fudan.edu.cn; \{jzhao, gao.yue, qkun\}@fudan.edu.cn)\\
\textsuperscript{\dag} Shanghai Spacesail Technologies Co., Ltd, Shanghai, China (Email: \{jingyi.qian, lin.shang\}@spacesail.net)
}
}

\maketitle

\begin{abstract}
The rapid deployment of low Earth orbit (LEO) satellite constellations has established high-throughput space-based networking as a core objective of 6G evolution. However, frequent inter-satellite link (ISL) disruptions pose significant challenges for traffic engineering (TE): link failures invalidate pre-configured path allocations and demand fast recovery to prevent performance degradation. Existing approaches lack dedicated failure-handling mechanisms and typically rely on end-to-end path reallocation, which incurs substantial control overhead and secondary congestion. To address these limitations, we propose Caerus, a TE framework featuring a localized fast failure recovery mechanism based on pre-computed local backup paths. Caerus leverages the regular structure of satellite topologies to enable autonomous data-plane rerouting without controller intervention, preserving path continuity and allowing learning-based TE models to be reused without retraining. Experimental results demonstrate that Caerus achieves demand satisfaction rates comparable to linear programming while maintaining low computational overhead. Compared to state-of-the-art centralized TE algorithms, Caerus reduces failure-induced congestion by 34.8\% to 53.7\% across medium to large-scale constellations. In a mega-constellation of 1,584 satellites, our localized rerouting satisfies 8.9\% to 41.0\% more traffic demand than traditional end-to-end rerouting under failure rates of 3\% to 10\%.
\end{abstract}


\begin{figure*}[!h]
    \centering
    \begin{subfigure}[b]{0.4\linewidth}
        \centering
        \includegraphics[width=\linewidth]{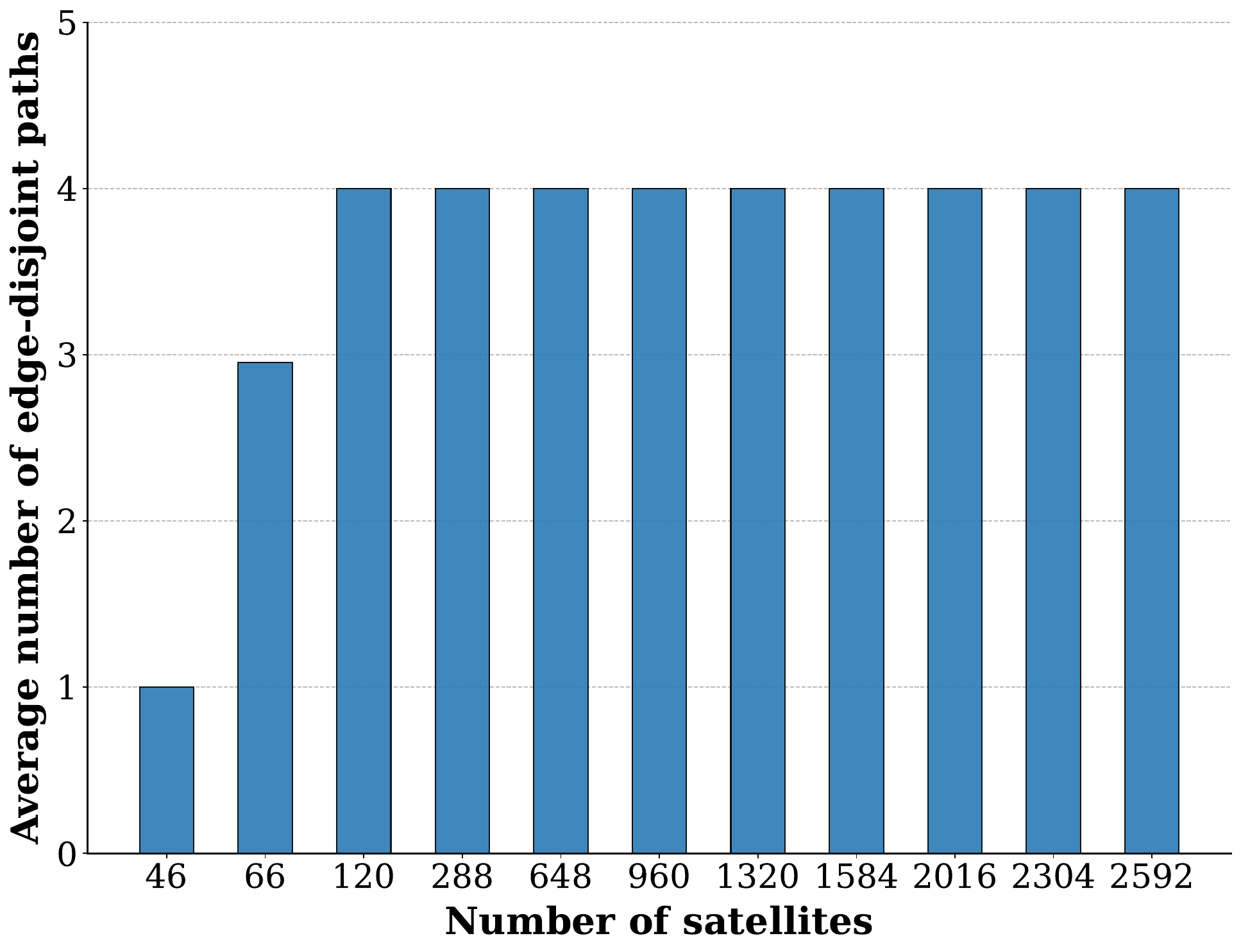}
        \caption{Avg. EDKSP paths}
        \label{fig:avg_edksp}
    \end{subfigure}
    \hspace{0.08\linewidth} 
    \begin{subfigure}[b]{0.4\linewidth}
        \centering
        \includegraphics[width=\linewidth]{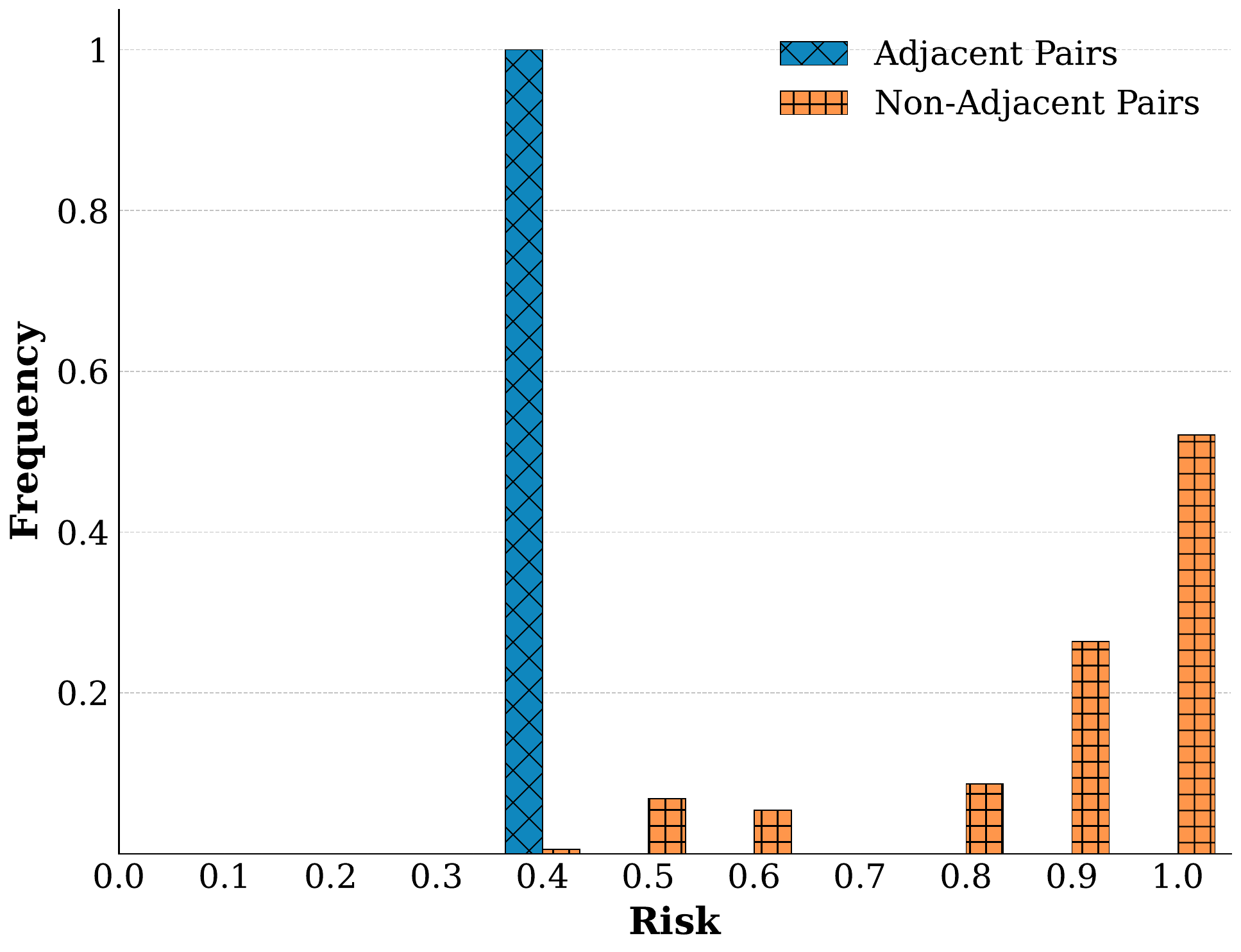}
        \caption{KSP risk: Starlink}
        \label{fig:risk_starlink}
    \end{subfigure}

    \caption{(a) Average number of edge-disjoint paths per node pair across Walker-Delta topologies. (b) Distribution of the maximum edge risk ratio for KSP paths ($K=8$) on Starlink, for adjacent vs.\ non-adjacent node pairs.}
    \label{fig:risk_analysis_combined}
\end{figure*}

\section{Introduction}
Low Earth Orbit (LEO) satellite constellations such as Starlink have become a core building block of next-generation global network infrastructure. Their low orbital altitudes (typically 500--1,200~km) deliver high capacity and fiber-like latency with ubiquitous coverage, extending connectivity to remote and underserved regions.

Unlike terrestrial wide area networks (WANs) with relatively static topologies, LEO constellations are in constant flux: Starlink reports global reconfigurations as frequent as every 15 seconds~\cite{mohan2024multifaceted}, and re-establishing a disrupted laser ISL takes from several seconds to tens of seconds~\cite{im2023distributed}. Traffic engineering (TE) must therefore reroute affected flows quickly and with minimal control-plane overhead. Distributed TE reacts locally but, lacking a global view, induces link congestion and hotspots~\cite{sate51}. Software-Defined Networking (SDN) restores global optimality by centralizing TE, yet centralized recovery does not adequately keep up with the frequency of ISL failures.

Proactive schemes such as FFC~\cite{re7} and Flexile~\cite{flexile} pre-compute backup configurations and reserve spare capacity, buying fast recovery at the cost of resource efficiency, while requiring an accurate failure model: FFC must enumerate over $10^9$ scenarios for a 1,000-link network tolerating three concurrent failures, and Flexile still reports link loads 10\%--20\% above capacity under unanticipated conditions---assumptions untenable in a topology that reconfigures every few seconds. Reactive rerouting is cheaper, and learning-based methods such as Teal~\cite{teal} infer new allocations in milliseconds. The recomputation, however, is still triggered by a ground controller: satellites outside its field of view need five additional forwarding hops on average, inflating response time $10.6\times$~\cite{zhang2025eunomia}. Worse, end-to-end reallocation pushes displaced traffic onto the few surviving paths, triggering secondary congestion on otherwise healthy links.

We therefore propose Caerus, a TE framework built around data-plane localized failure recovery. Our core insight is that the regular, densely connected satellite topology supplies abundant detours between adjacent nodes, so every ISL can be equipped with its own pre-computed local backup set. Upon detecting a failure, the upstream satellite uses Segment Routing over IPv6 (SRv6) to steer affected traffic onto such a detour entirely within the data plane, requiring neither controller intervention nor global path recomputation. Because the end-to-end path remains logically intact, congestion is confined to the failure neighborhood and pre-trained TE models stay valid without retraining. Caerus attains demand satisfaction comparable to exact linear programming while reducing newly congested links by 34.8\%--53.7\% relative to Teal on the Kuiper and Starlink topologies, and satisfies up to 41.0\% more demand than end-to-end rerouting at 1,584 satellites.

The contributions of this paper are summarized as follows:
\begin{itemize}
\item We measure the bottleneck risk of candidate path sets in Walker-Delta constellations~\cite{walker1984satellite} and show that adjacent node pairs expose far lower risk than non-adjacent ones, giving a quantitative basis for repairing failures locally rather than reallocating end to end.
\item We design a controller-free recovery mechanism based on SRv6, using per-link backup paths whose on-board state is bounded by nodal degree rather than constellation size, and which preserves logical path continuity so a pre-trained TE policy survives failures without retraining.

\item Across constellation sizes, Caerus achieves near-LP
demand satisfaction and 34.8\%--53.7\% fewer failure-induced
congested links than a state-of-the-art learning-based TE scheme. At 1,584 satellites, its local
recovery module with WCMP satisfies up to 41.0\% more
demand than end-to-end rerouting.
\end{itemize}

\section{Background}
\textbf{Traffic engineering.} Path-based traffic engineering (TE) systems pre-compute candidate paths and dynamically adjust traffic splitting ratios. With SDN, centralized TE algorithms significantly improve throughput through global optimization~\cite{ncflow,pop}. However, traditional LP solvers require minutes to hours for large topologies~\cite{sate}. Recent learning-based TE approaches~\cite{teal,huang2023gnn} enable millisecond-level inference, but most are trained on fixed and static topologies and thus struggle with topology changes in dynamic LEO environments.

\textbf{Failure recovery.} Link failures are particularly challenging in LEO constellations due to dynamic topologies and harsh operating environments. Proactive schemes such as FFC~\cite{re7} and probabilistic protection~\cite{flexile} pre-compute backup configurations for anticipated failures, but incur substantial resource overhead and may still cause link overload under unexpected conditions. Reactive schemes instead reroute traffic through local detours: distributed rerouting based on neighboring link states achieves recovery success rates above 95\%~\cite{im2023distributed}, while SR-based fast rerouting with precomputed detour SIDs and Loop-Free Alternates (LFA) has been shown to improve update-time performance by up to 74.3\%~\cite{chen2023frr}. 
Closest to our mechanism, ReWeave~\cite{reweave} applies local backup paths to terrestrial WANs without controller involvement, yet targets general ISP topologies and does not exploit the dense, regular structure of satellite constellations. Thus efficiently coordinating fast local recovery with network-wide traffic engineering in dynamic LEO topologies remains an open challenge.

\textbf{SRv6 and LEO topology.} Segment Routing over IPv6 (SRv6) encodes an explicit forwarding path as an ordered list of Segment IDs (SIDs) in the IPv6 header~\cite{rfc8986}. Packets are steered along the SID sequence without maintaining per-flow state at intermediate nodes, making SRv6 suitable for resource-constrained satellite platforms~\cite{liang2025green}. Segment routing has already been applied to satellite TE and fast rerouting: delay-bounded traffic splitting with LFA-based protection reduces the maximum satellite load by approximately 30\%~\cite{zhang2024segment}. An upstream node can likewise insert a detour SID list upon failure and redirect traffic entirely within the data plane, which is the capability our mechanism builds on.

\begin{figure*}[!h]
    \centering
    \begin{subfigure}[b]{0.29\textwidth}
        \centering
        \includegraphics[width=\linewidth]{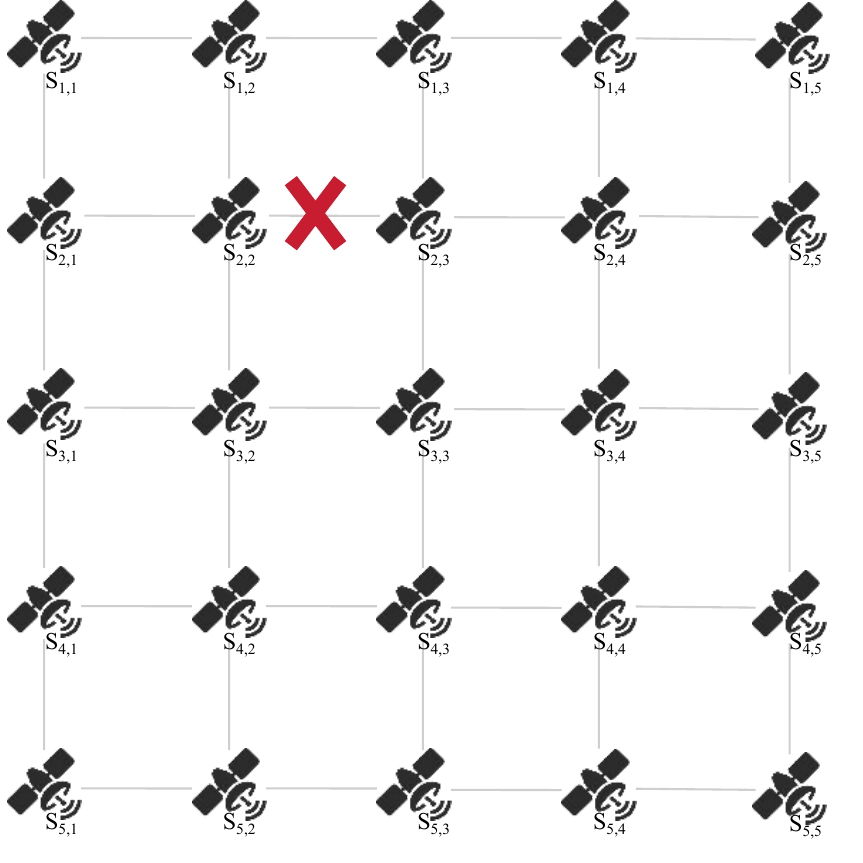}
        \caption{Illustrative Topology}
        \label{fig:toy_topo}
    \end{subfigure}
    \hfill
    \begin{subfigure}[b]{0.29\textwidth}
        \centering
        \includegraphics[width=\linewidth]{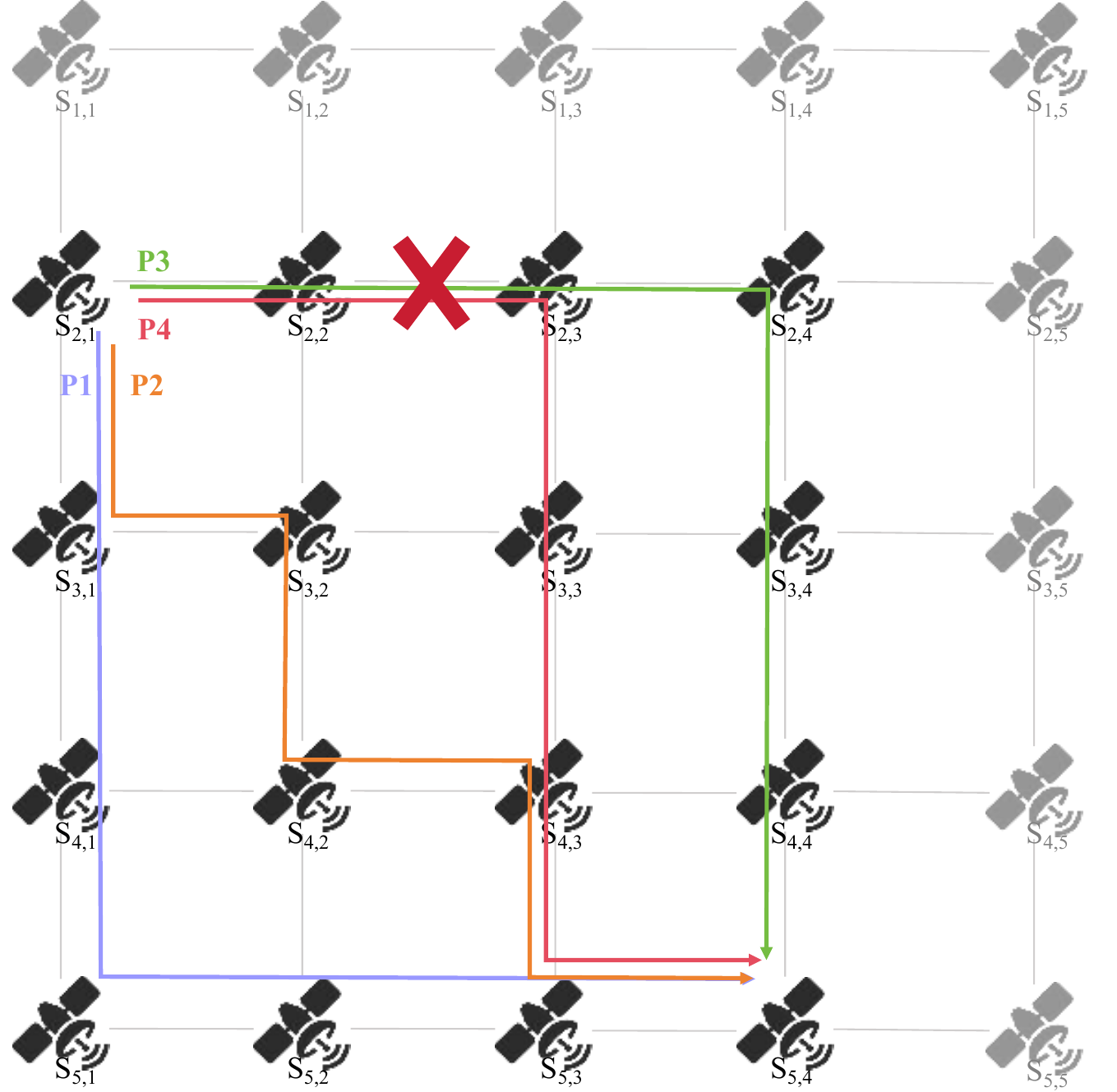}
        \caption{End-to-End Rerouting}
        \label{fig:toy_e2e}
    \end{subfigure}
    \hfill
    \begin{subfigure}[b]{0.29\textwidth}
        \centering
        \includegraphics[width=\linewidth]{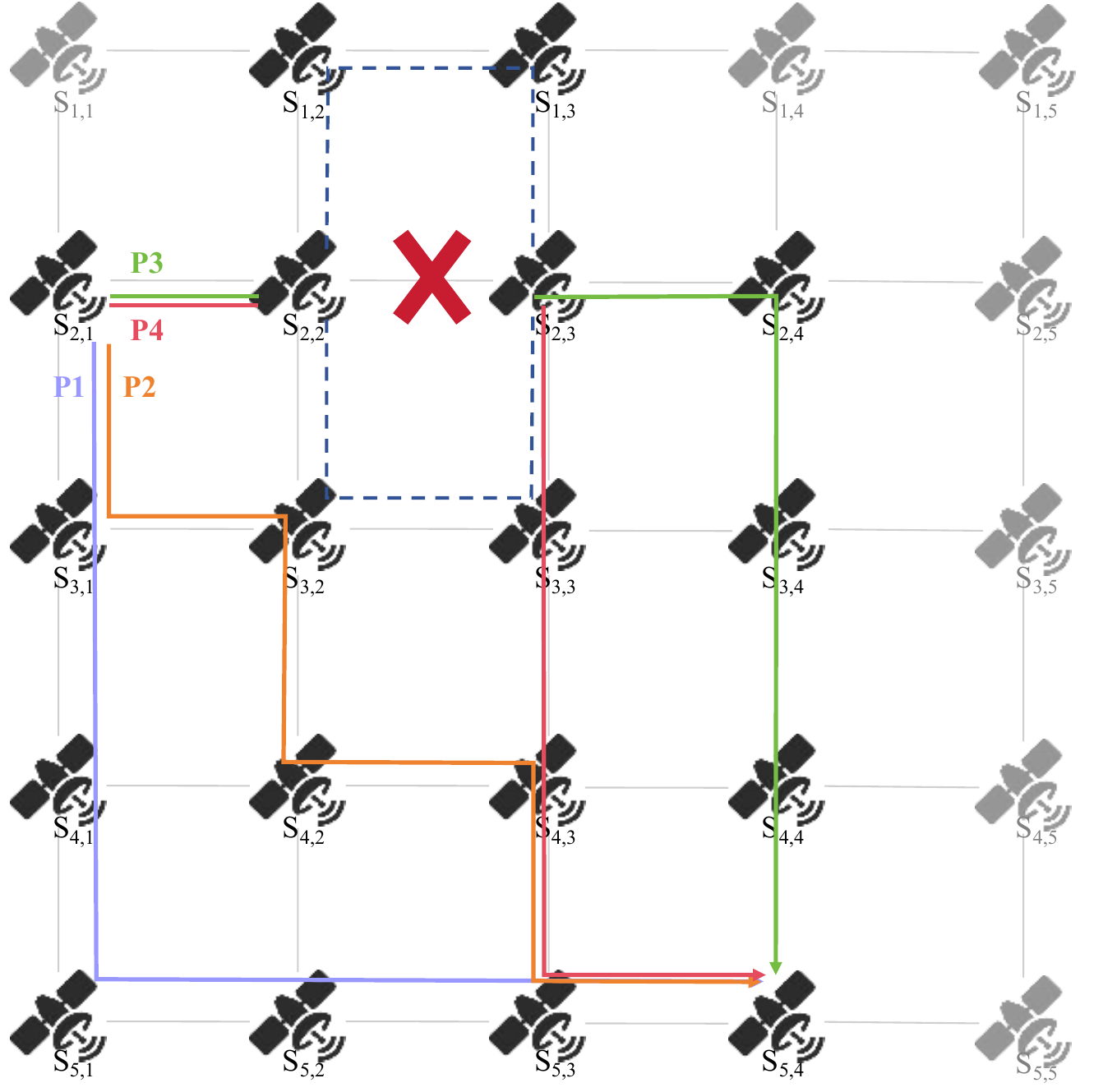}
        \caption{Caerus}
        \label{fig:toy_ours}
    \end{subfigure}

    \caption{Example topology and path behaviors under single-link failure: (a) illustrative topology; (b) behavior of KSP-based rerouting; (c) behavior of our proposed localized rerouting scheme.}
    \label{fig:toy_example}
\end{figure*}

\section{Motivation and Key Insights}
\label{sec:motivation}

\subsection{Motivation}
Since the candidate path set is pre-computed and updated infrequently, path selection bounds what any splitting policy can achieve. Two strategies dominate TE systems: \textbf{KSP}, the $K$ shortest paths between a pair~\cite{yens}, and \textbf{EDKSP}, the edge-disjoint variant. To quantify a path set's dependence on a single link, we adopt bottleneck risk~\cite{kumar2018semi}, the largest fraction of paths in $P_{u,v}$ carried by any one edge:
\begin{equation}
\label{eq:risk}
\text{Risk}(u,v) = \max_{e} \ \frac{|\{p \in P_{u,v} : e \in p\}|}{|P_{u,v}|}
\end{equation}
A set of high risk collapses when its bottleneck edge fails. We measure this with $K=8$ across scales, separating adjacent from non-adjacent pairs.

Under KSP (Fig.~\ref{fig:risk_starlink}), the risk for non-adjacent pairs frequently approaches $1.0$, since low nodal degree forces end-to-end paths to share bottleneck links. Adjacent pairs instead concentrate near $0.375$, as the four ISL transceivers per satellite let local detours depart in genuinely distinct directions. Under EDKSP, disjointness caps any edge at risk $1/|P_{u,v}|$, so no failure invalidates more than one path, but Fig.~\ref{fig:avg_edksp} shows the disjoint-path count converges to $4$, pinned by the nodal degree, where prior work~\cite{zuzic2023sparse} requires $O(\log n)$ paths to approach optimal TE. A pair thus enters a failure with three survivors and no spare diversity, and the disrupted share falls on paths already carrying their optimized load.

Neither failure is repaired by tuning $K$: the nodal degree bounds the disjoint-path count, and in a degree-4 grid end-to-end routes must share bottlenecks. Escaping the tension requires diversity that does not come from additional end-to-end paths, which is exactly what the adjacent-pair measurement shows is available locally.

\subsection{Key Insights}
\label{sec:insights}
Our key insight is that end-to-end path diversity and failure-recovery diversity need not come from the same mechanism. Rather than choosing between KSP and EDKSP, we compose them along orthogonal axes: EDKSP provides $K$ edge-disjoint end-to-end paths and augments each link along these paths with $B$ independent local detours computed by adjacent-pair KSP, combining global disjointness with local path diversity. This changes what a failure costs. Under EDKSP alone, a failure on $p_{n,x}$, the $x$-th candidate path of pair $n$, removes that path outright and leaves $K-1$ survivors. The composite scheme repairs it in place, so $p_{n,x}$ stays logically available and the source keeps splitting over all $K$ paths as trained. 
This design offers more recovery alternatives while confining route changes to local detour segments, thereby limiting the scope of traffic redistribution and its impact on other links.

Fig.~\ref{fig:toy_example} makes this concrete on a $5 \times 5$ grid of 100~Gbps ISLs, where 120~Gbps from $S_{2,1}$ to $S_{5,4}$ is split evenly over four paths at 30~Gbps each and $(S_{2,2}, S_{2,3})$ fails. Under source rerouting (Fig.~\ref{fig:toy_e2e}) the failure invalidates $P_3$ and $P_4$, and their combined 60~Gbps converges on bottlenecks such as $(S_{5,3}, S_{5,4})$ regardless of the redistribution ratio, whose load spikes to 120~Gbps and exceeds capacity. Under localized rerouting (Fig.~\ref{fig:toy_ours}) node $S_{2,2}$ diverts the disrupted traffic along two local detours: $P_3$ and $P_4$ stay logically intact for the source, the pre-trained policy still applies, and the bottleneck holds at a safe 90~Gbps.

\section{System Model and Design}

\begin{figure*}[t]
    \centering
    \includegraphics[width=0.9\textwidth]{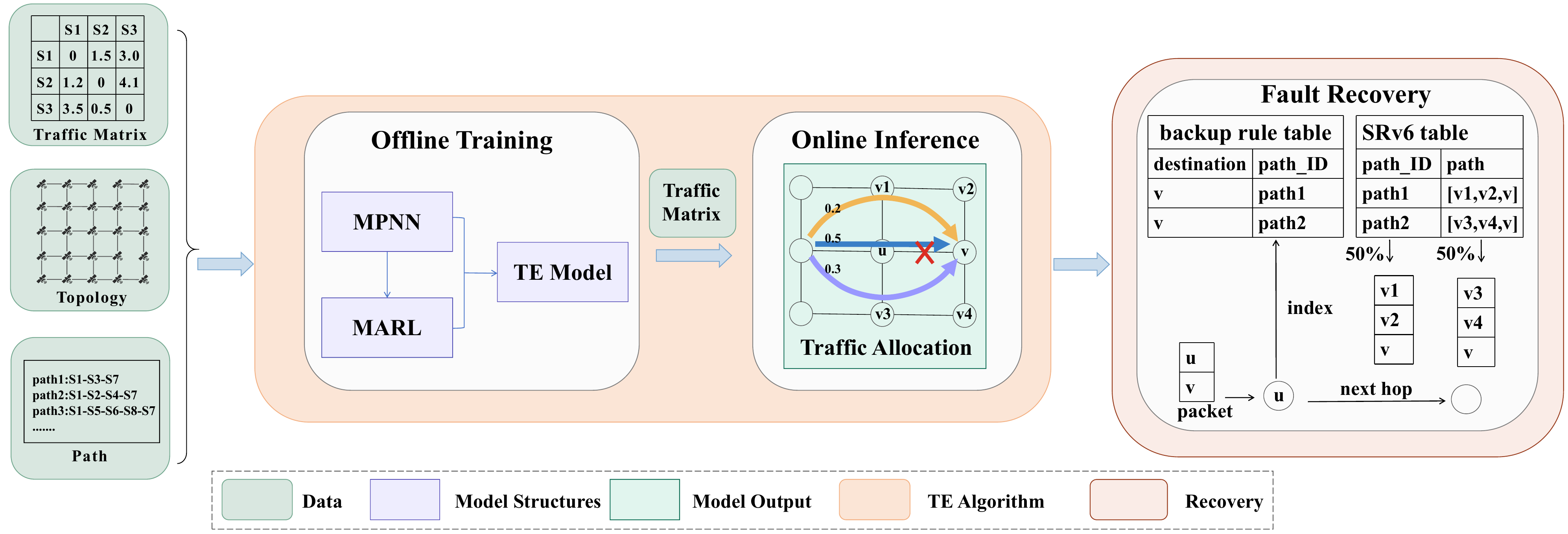}
    \caption{Modules of Caerus, comprising offline training, online inference, and the SRv6-based fault recovery module.}
    \label{fig:architecture}
\end{figure*}

Fig.~\ref{fig:architecture} shows the three modules of Caerus. Following~\cite{teal,huang2023gnn}, we adopt a multi-agent
reinforcement learning (MARL) framework with a message-passing
neural network (MPNN) for traffic allocation. During offline training, the framework learns a TE policy from historical traffic and topology data. At run time, online inference maps the current demand matrix to per-path splitting ratios. Upon a link failure, the fault recovery module reroutes the affected traffic in the data plane via SRv6 and pre-computed local backup paths.

Building on this framework, our design focuses on two mechanisms: computing end-to-end paths together with local backup paths, and localized data-plane fault recovery via SRv6 that preserves the pre-trained TE policy without retraining.

\subsection{Network and Traffic Engineering Model}

We model the LEO network as a time-varying directed graph $\mathcal{G}(t)=(\mathcal{V},\mathcal{E}(t))$ with nodes $\mathcal{V}$ and links $\mathcal{E}(t)$. Since satellite trajectories are deterministic, the evolution of $\mathcal{E}(t)$ is periodic and predictable, so we partition operation time into slots and treat the topology within each slot as a quasi-static snapshot.

Per snapshot we compute $K$ candidate paths $\mathcal{P}_n=\{p_{n,1},\dots,p_{n,K}\}$ for each of the $N$ source-destination pairs, and generate a demand matrix $D\in\mathbb{R}^{M_s\times M_s}$ with the gravity model of Sec.~\ref{sec:setup}, where $M_s$ is the number of satellites in the constellation. Let $w_{n,x}$ be the split ratio of path $p_{n,x}$ with $\sum_x w_{n,x}=1$, and $\alpha_{n,x}$ the loss rate on that path when the offered load exceeds link capacity. Our objective is to maximize the Demand Satisfaction Ratio (DSR), the delivered share of total demand:
\begin{equation}
    \max\ \mathrm{DSR} = \frac{\sum_{n=1}^{N}\sum_{x=1}^{K} d_n w_{n,x}(1-\alpha_{n,x})}{\sum_{n=1}^{N} d_n}.
\end{equation}

\subsection{Path Calculation Method}
\label{sec:path_cal}
Following the composition of Sec.~\ref{sec:insights}, we generate paths differently for the two layers.

For each source-destination pair we compute up to $K$ edge-disjoint shortest paths (EDKSP), obtained by iteratively taking the shortest path and pruning its edges. Disjointness ensures that any single failure disrupts at most one candidate path and keeps the routing table compact. Each satellite maintains only four ISLs, so the number of edge-disjoint paths is capped at $K=4$. This layer alone is therefore not robust. The local layer supplies the missing diversity.

For each protected directed link $e=(u,v)$, we temporarily
remove $e$ from the snapshot topology and pre-compute $B$ shortest paths (KSP) as local backups. Here we prioritize abundance over disjointness and let detours share edges, maximizing the number of ways to bypass a failed link. This is cheap because each detour only needs to leave $u$ and re-enter $v$, and effective because adjacent pairs show the low bottleneck risk of Fig.~\ref{fig:risk_analysis_combined}. Traffic is rerouted around the failed segment without global recomputation, leaving the trained splitting policy intact.

\subsection{Fault Recovery Scheme}
Most TE schemes route failure handling through a ground controller over ground--satellite links (GSLs), incurring latency and overhead that preclude real-time response~\cite{zhang2025eunomia}. We instead patch paths locally in the data plane, letting satellites detour around a failure without altering global traffic ratios or involving the controller.

\textbf{On-board forwarding state.} 
Satellites operate under far tighter memory constraints than terrestrial routers, so each node maintains only two compact tables. The \emph{Traffic Rule Table} manages the splitting policies for all $M_s-1$ destinations: for each destination, $K$ candidate paths are maintained, yielding $K(M_s-1)$ base entries. Backup entries, in contrast, are considerably cheaper: a local detour only needs to bypass the failed link and reach an adjacent neighbor. A satellite of degree $d$ therefore stores only $B \times d$ backup entries indexed by its neighbors, where $B$ is the number of local backup paths maintained per neighbor. With the typical degree $d=4$, the local backup entry count is roughly $4B$, regardless of constellation size. The \emph{SRv6 Path Table} maps path IDs to ordered SID lists. In SRv6~\cite{rfc8986}, a packet's forwarding path is determined by the SID sequence in its routing header. Since local detours are short, the inserted lists remain compact.

\textbf{Controller-independent recovery.} Eliminating the controller round-trip, recovery is carried out entirely by the forwarding plane using only on-board state. Consider a failed ISL $e=(u,v)$. When a packet arrives at $u$ with intended next-hop $v$,
node $u$ distributes the affected traffic equally among
its pre-installed local backup paths
(Sec.~\ref{sec:path_cal}) and encapsulates packets assigned
to each backup with the corresponding SID list to steer
them to $v$, so the repair is confined to the broken segment and completes without any exchange with the controller. Because the original path set stays logically intact, the pre-trained splitting policy remains valid without retraining. Where no local detour exists, the mechanism falls back to upstream rerouting as a fallback defense.

\begin{figure*}[t]
    \centering
    \begin{subfigure}[b]{0.3\textwidth}
        \centering
        \includegraphics[width=\linewidth]{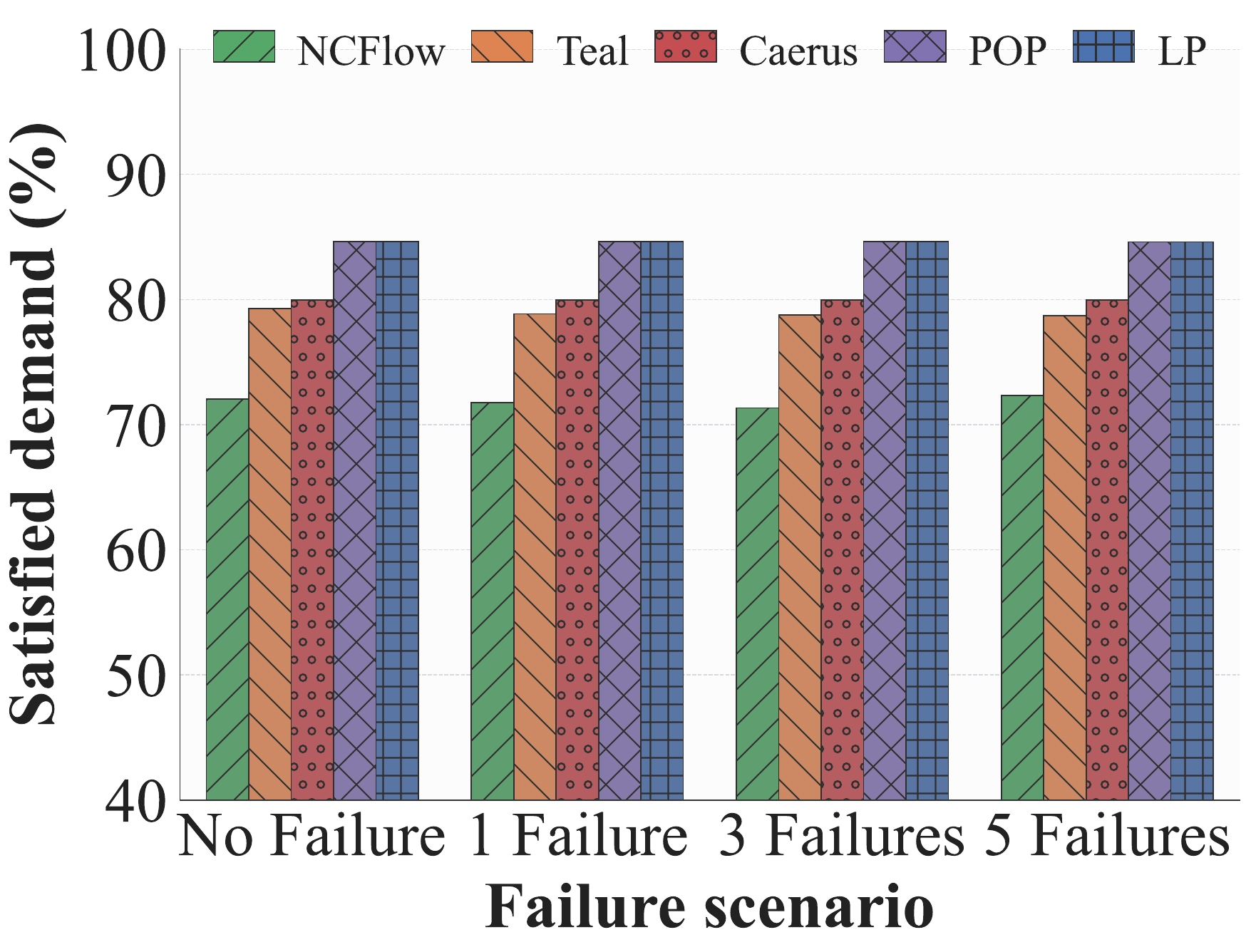}
        \caption{Iridium (66 nodes)}
        \label{fig:dsr_iridium}
    \end{subfigure}
    \hfill
    \begin{subfigure}[b]{0.3\textwidth}
        \centering
        \includegraphics[width=\linewidth]{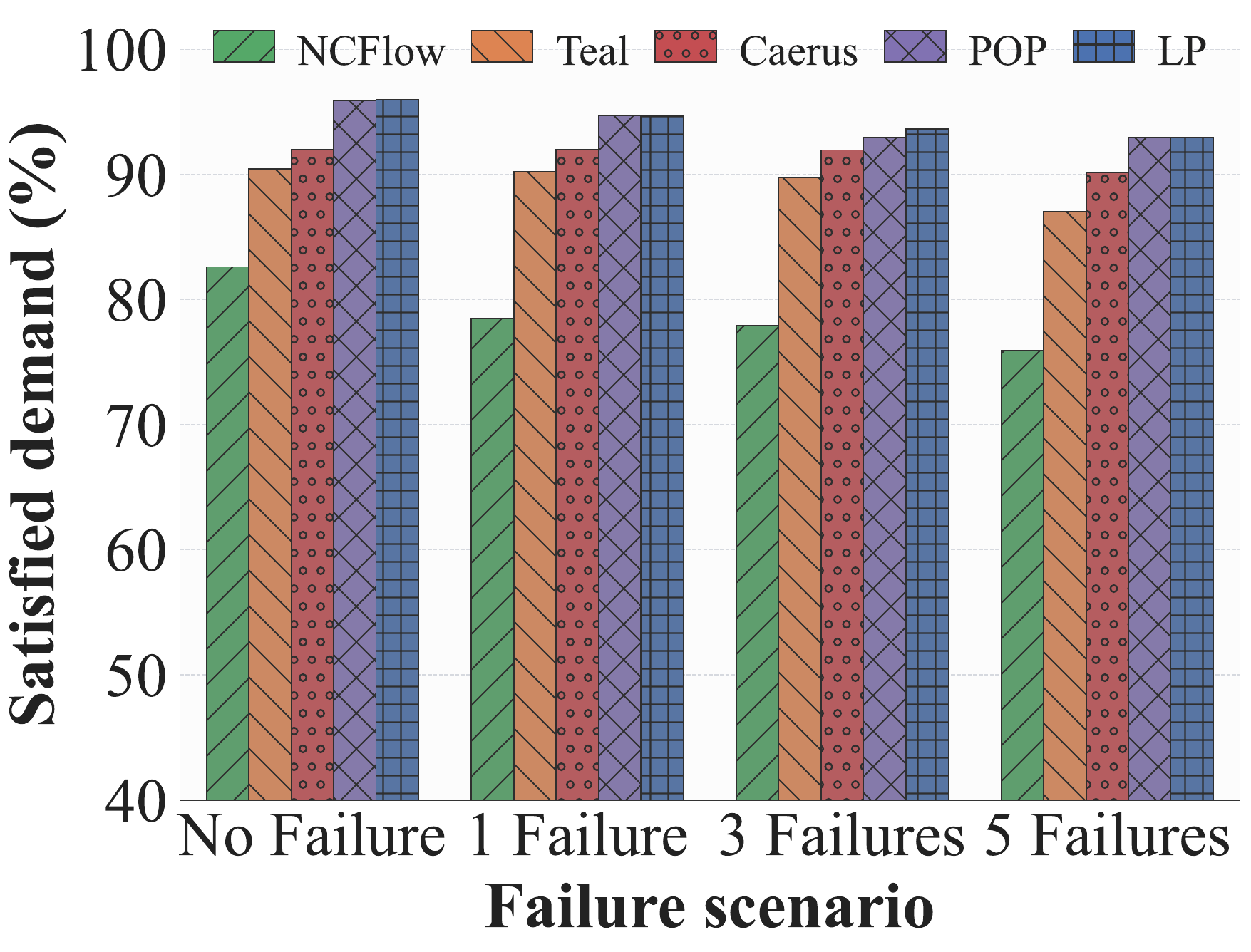}
        \caption{Kuiper (140 nodes)}
        \label{fig:dsr_kuiper}
    \end{subfigure}
    \hfill
    \begin{subfigure}[b]{0.3\textwidth}
        \centering
        \includegraphics[width=\linewidth]{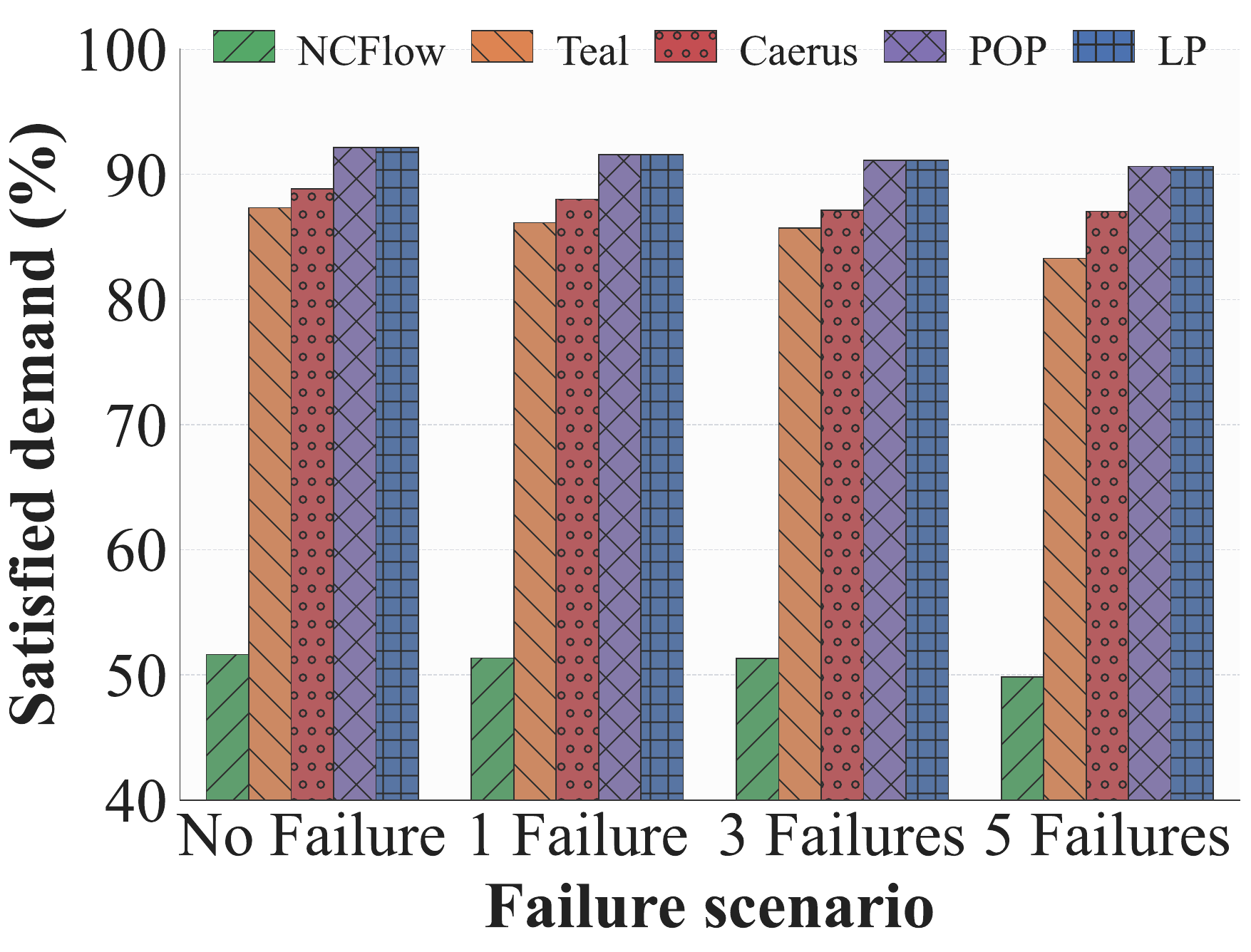}
        \caption{Starlink-small (396 nodes)}
        \label{fig:dsr_starlink}
    \end{subfigure}

    \caption{Demand Satisfaction Ratio (DSR) under different link failure scenarios across three constellation topologies: (a) Iridium, (b) Kuiper, and (c) Starlink-small. Caerus consistently outperforms Teal and achieves near-optimal solutions.}
    \label{fig:dsr_evaluation}
\end{figure*}
\section{Evaluation}

\subsection{Experimental Setup}\label{sec:setup} 

\textbf{Topologies and traffic.} We use Hypatia~\cite{Hypatia} to generate topologies from real orbital parameters at three scales: \textbf{Iridium}, 66 nodes in 6 planes of 11 at
$\approx$780~km; \textbf{Kuiper}, a sampled 140-node sub-constellation of 7 planes of 20 at $\approx$600~km; and \textbf{Starlink}, 396 first-shell satellites in 22 planes of 18 at 550~km, a configuration adopted from SaTE~\cite{sate}. Sec.~\ref{sec:5.4} additionally evaluates the full single-shell Starlink network of 1,584 satellites. Traffic matrices come from the gravity model~\cite{gravity_model}: satellites are mapped each slot to the continent below them and weighted by population density, economic density, and local time, with demand proportional to the product of weights and perturbed by Gaussian noise of mean $1$ and standard deviation $0.05$.

\textbf{Baselines and metrics.} We compare against \textbf{LP}~\cite{gurobi}, the exact
multi-commodity flow solution from Gurobi that serves as our optimality reference;
\textbf{NCFlow}~\cite{ncflow} and \textbf{POP}~\cite{pop}, which scale LP by decomposing
the network into coordinated regions and by partitioning demands across capacity-scaled
replicas solved in parallel; and \textbf{Teal}~\cite{teal}, the state-of-the-art
learning-based scheme and our closest comparison point, since it shares our learning substrate but
recovers by end-to-end reallocation. We report DSR and the link-level congestion measure
of Sec.~\ref{sec:5.3}. Paths are pre-computed offline: $K=4$ edge-disjoint paths per pair
for global steering, $B=8$ shortest paths per adjacent pair for local recovery.

\subsection{Robustness under Link Failures}
\label{sec:5.2}

We inject 1, 3, and 5 link failures into each topology, selecting links at random and zeroing their capacity. As Fig.~\ref{fig:dsr_evaluation} shows, Caerus approaches the optimal LP solution under every failure condition while degrading more gracefully than Teal.

On the smallest Iridium topology, all schemes achieve reasonably good demand satisfaction and remain robust under failures. On failure-free Kuiper, NCFlow satisfies only 82.6\% of demand against LP's 96.0\%, while Caerus reaches 92.0\%. Under failures Caerus is the more robust of the two learning-based schemes: Teal recomputes allocations by zeroing failed capacities, yet its DSR falls by up to 3.5\% on Kuiper against only 1.7\% for Caerus.

On the 396-node Starlink topology, Caerus maintains near-optimal performance, coming within 3.3\% of LP's demand satisfaction, while NCFlow degrades significantly, satisfying only 51.6\% of demand even in failure-free scenarios. Under failure conditions, Caerus remains highly robust: even with 5 link failures injected, its satisfaction rate drops by only 1.8\%. 
Furthermore, the solving times of LP and POP increase
rapidly with topology scale, whereas Caerus completes
traffic allocation in a single forward inference pass.
On this topology, measurements on an Intel Core i5-14400F
with 32~GB RAM  show
that Caerus achieves approximately $48\times$ and
$20\times$ speedups over LP and POP, respectively, 
based on mean solving or inference time per
traffic matrix, excluding one-time initialization.
Compared with Teal, Caerus enables fast recovery in the data plane, avoiding the excessive control-plane signaling overhead and convergence latency.

\begin{figure}[h]
    \centering
    \includegraphics[width=0.85\columnwidth]{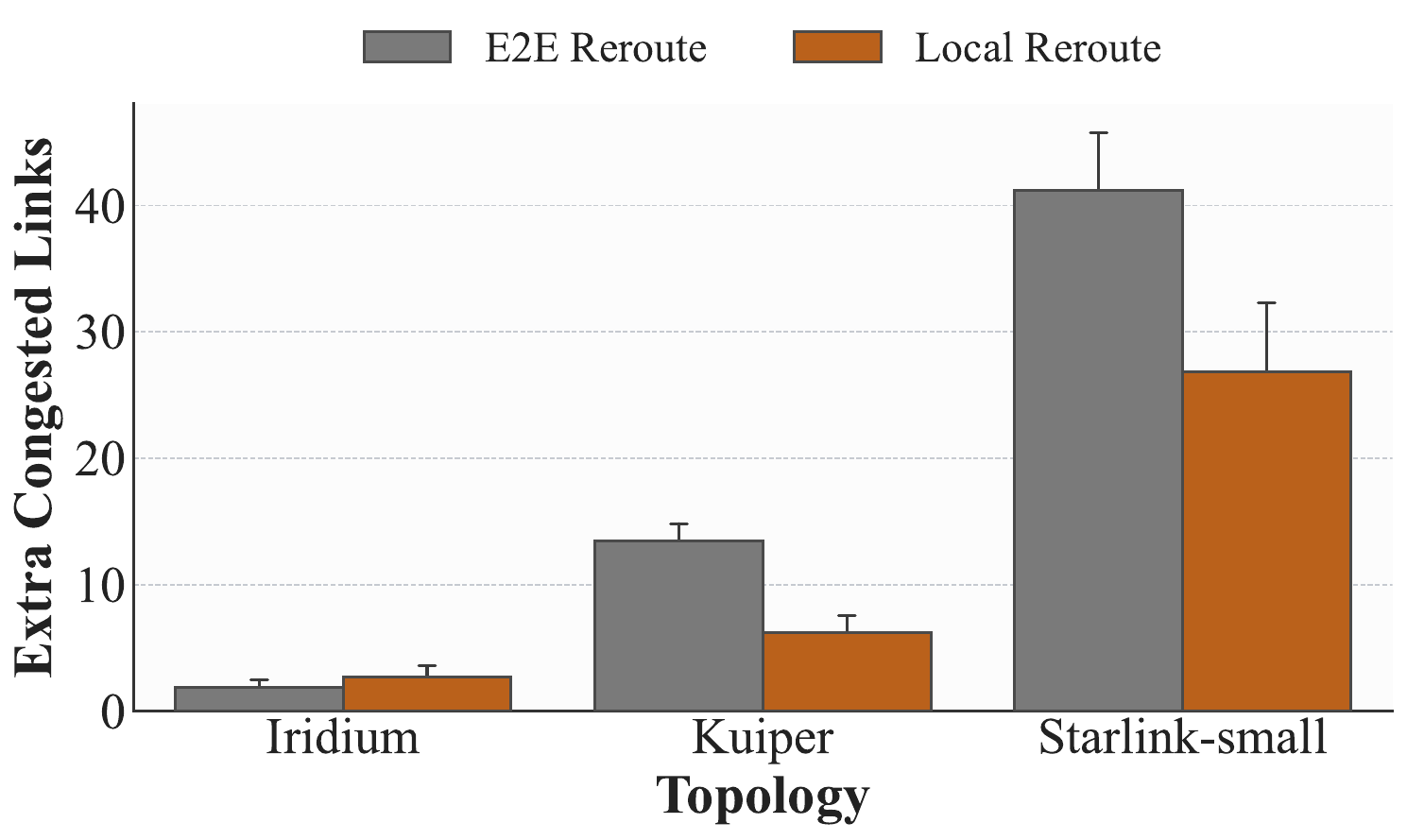}
    \caption{Newly congested links induced by each rerouting mechanism under 1\% link failures across three topologies.}
    \label{fig:eval_congestion_comparison}
\end{figure}
\subsection{Congestion Analysis Under Failure Scenarios}
\label{sec:5.3}

DSR alone can hide where recovered traffic lands, so we measure the collateral damage directly: injecting a 1\% link failure rate into all three topologies, we count \textit{newly congested links}---those exceeding 100\% utilization solely because of rerouting, as illustrated in Fig.~\ref{fig:eval_congestion_comparison}.

On sparse Iridium the two schemes are nearly indistinguishable, since few failures there cascade into widespread congestion. The gap opens with scale: on 140-node Kuiper and 396-node Starlink, Caerus reduces newly congested links by 53.7\% and 34.8\% respectively against Teal. End-to-end rerouting invalidates whole paths and funnels all affected traffic onto a few surviving routes, so the load lands on remote bottlenecks with high risk and cascades onto healthy links. Caerus repairs only the failed segment, preserving the optimized ratios on surviving segments and confining the displaced load to the low-risk neighborhood of the failure.

\begin{figure}[h]
    \centering
    \includegraphics[width=0.85\columnwidth]{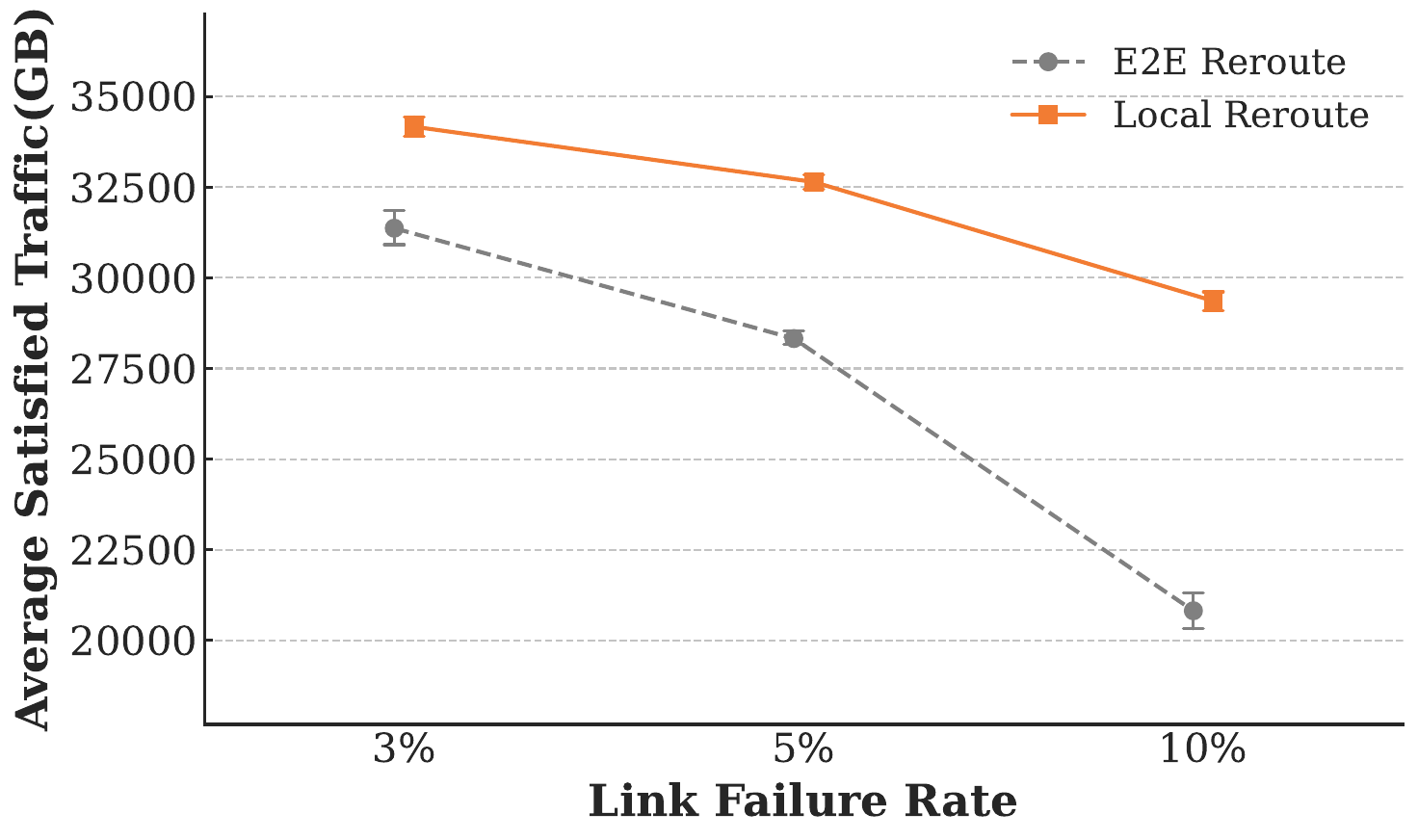}
    \caption{End-to-end versus localized rerouting under varying link failure ratios in a 1,584-satellite Starlink topology.}
    \label{fig:eval_starlink_robustness}
\end{figure}

\subsection{Scalability in Mega-Constellation Scenarios}
\label{sec:5.4} 

To test the recovery mechanism at mega-constellation scale, we decouple it from the learning-based TE solver and pair it with Weighted Cost Multi-Path (WCMP)~\cite{wcmp}, which generalizes equal-cost multipath (ECMP) routing by weighting each path and splitting traffic proportionally. Exact LP is computationally prohibitive at 1,584 nodes and a learning-based solver would need retraining that confounds the comparison. Since the question here is only whether localized rerouting outperforms end-to-end rerouting, WCMP provides a stable, near-optimal baseline.

On a 1,584-satellite Starlink topology with link failure ratios of 3\%, 5\%, and 10\%, Fig.~\ref{fig:eval_starlink_robustness} shows end-to-end reallocation degrading steeply as the ratio grows, while localized rerouting satisfies an additional 8.9\%, 15.2\%, and 41.0\% of demand. The widening margin is the expected signature of the mechanism: the more links fail, the more end-to-end paths are invalidated wholesale and the more traffic converges on the surviving few, whereas local repair keeps each failure's consequences within its own neighborhood. As the local recovery module runs independently of the TE computation, it can be deployed as a lightweight, plug-and-play component alongside large-scale learning-based TE solvers~\cite{sate}, providing fast data-plane failure recovery without compromising global optimization.

\section{Conclusion}

We presented Caerus, a traffic engineering framework built around data-plane fast failure recovery. Caerus combines SRv6 with pre-stored adjacent-node backup paths to reroute locally, bypassing failed links without ground-controller reporting or global recomputation. The design rests on a measured property: adjacent node pairs expose far lower bottleneck risk than non-adjacent ones, so repairing a failure locally disperses the displaced traffic instead of concentrating it, and because the end-to-end path set stays logically intact a pre-trained splitting policy survives the failure without retraining.

Across topologies of different scales, Caerus attains near-optimal demand satisfaction while reducing failure-induced congested links by 34.8\%--53.7\% against a state-of-the-art learning-based TE algorithm. Further, acting as a lightweight data-plane primitive, our localized recovery mechanism satisfies 8.9\% to 41.0\% more traffic demand than traditional end-to-end rerouting strategies under failure rates ranging from 3\% to 10\% in ultra-large-scale satellite networks, and integrates seamlessly with control-plane TE solvers for fast, highly available link-failure handling in dynamic LEO constellations.

\section*{Acknowledgment}
This work was supported by the Shanghai Municipal Commission of Economy and Informatization (2025-GZL-RGZN-01006, Multimodal Large Model R\&D and Application for Digital-Intelligent Operations and Maintenance of Space-Air-Ground Integrated Networks).

\bibliographystyle{IEEEtran}
\bibliography{ref}

\end{document}